\documentclass[11pt]{article}

\usepackage[letterpaper,margin=1in]{geometry}
\usepackage[T1]{fontenc}
\usepackage[utf8]{inputenc}
\usepackage{lmodern}
\usepackage{amsmath,amssymb}
\usepackage{graphicx}
\usepackage{xcolor}
\usepackage{booktabs}
\usepackage{float}
\usepackage{caption}
\usepackage[super,sort&compress,comma]{natbib}
\usepackage{authblk}
\usepackage{setspace}
\usepackage[hidelinks]{hyperref}

\graphicspath{{figures/}}
\title{Controlling the room-temperature diffusion of water confined to carbon nanotubes: electric field-induced crystallization versus deformation-induced melting}

\author[1,*]{Bruno H. S. Mendon\c{c}a}
\author[2]{Glauber W. Pereira}
\author[1]{H{\'e}lio Chacham}
\author[2]{Elizane E. de Moraes}
\affil[1]{Departamento de F{\'i}sica, ICEX, Universidade Federal de Minas Gerais, CP 702, Belo Horizonte 30123-970, MG, Brazil}
\affil[2]{Instituto de F{\'i}sica, Universidade Federal da Bahia, Campus Universit{\'a}rio de Ondina, Salvador 40210-340, BA, Brazil}
\affil[*]{Corresponding author: brunnohennrique13@gmail.com}
\date{}

\begin{document}

\maketitle

\begin{abstract}

Structural and dynamical properties of nanoconfined water differ markedly from those of bulk water and are a subject of intense research. In carbon nanotubes (CNTs), applied electric fields and mechanical deformation of the tube are two possible routes to control water transport, yet their combined effect is still unknown. We performed molecular dynamics simulations at 300~K of water confined to CNTs with diameters of 0.94--1.64~nm, under static electric fields of 0.34--1.36~V/nm parallel or perpendicular to the tube axis, considering straight, pristine tubes with circular cross sections and tubes that are wrinkled or kneaded (uniformly elliptical). In pristine tubes, axial fields arrest diffusive water motion above a threshold field that depends on tube geometry, ranging from 0.34 to 1.02~V/nm. In the (9,9) and (16,0) tubes, the diffusion coefficient then falls below $10^{-9}$~cm$^2$/s and the confined water forms ice-like structures with up to 97\% of the molecules fourfold hydrogen-bonded. Transverse fields polarize the water more weakly and can have the opposite effect on diffusion. CNT deformation suppresses the field-induced arrest: the dipoles align as strongly as in the pristine tubes, yet the hydrogen-bond network does not reorganize and the water remains mobile. This indicates a competition between field-induced water crystallization and deformation-induced melting. A neural network trained only on the field-on simulations recovers the zero-field diffusion with a mean relative error of 5.8\%. Channel geometry therefore determines whether field-induced polarization results in structurally ordered water, making channel deformation and applied fields complementary tools for nanofluidic control.

\end{abstract}

\section{Introduction}

Water confined in carbon nanotubes (CNTs) exhibits dynamical and structural properties that are quite distinct from those of the bulk liquid. Hummer et al. \cite{hummer2001water} showed that a narrow CNT conducts a hydrogen-bonded water wire in fast bursts; the low friction of the graphitic wall and the reduced number of hydrogen bonds (HBs) of confined water were later identified as the origin of this fast transport \cite{@10.1021/nl072385q}. The diffusion of confined water depends nonmonotonically on the diameter and chirality of the tube, because the confinement selects specific layered or ice-like arrangements of the molecules.\cite{mendoncca2019diffusion,mendoncca2020water,mendoncca2020water-2,mendoncca2023water} These confined structures are now accessible to experiment: vibrational electron energy-loss spectroscopy of individual CNTs has resolved diameter-dependent changes in the hydrogen bonding of the confined water and temperature-induced structural transitions toward ice-like phases.\cite{xu2026hydrogen} This sensitivity to geometry is attractive for applications in filtration, desalination, and nanofluidic devices \cite{aluru2023fluids,lemos2026dipole,li2025carbon,mendoncca2026influence}, but it also means that the transport properties of a real channel can depend strongly on its imperfections.

Mechanical deformation is one such imperfection: CNTs in bundles, membranes, and composites are flattened by van der Waals contact and external pressure, and wrinkled by axial compression or bending. In previous work, we showed that wrinkled and elliptically squeezed ("kneaded") CNTs
change the diffusion of water by modifying the balance between the hydrophobic wall and the HB network: deformation can either slow or accelerate the confined water, depending on the tube diameter and the type of deformation.\cite{mendoncca2019diffusion,mendoncca2020water,mendoncca2020water-2} 

External electric fields offer 
a second, tunable and reversible way to act on the confined water. Because water is polar, 
a field orients the molecular dipoles and, through the HB network, changes both the structure and the mobility of the confined water.
Axial fields can produce unidirectional transport of single-file water,\cite{su2011control} induce ordered ice-like structures and longer-lived HBs in CNTs of different diameters,\cite{winarto2015structures} and reduce the water flux as the field increases.\cite{zhang2021effect,zhang2024water} The direction of the field is decisive: as we and others have shown, fields
parallel and perpendicular to the tube axis affect the HB network, the spatial
distribution of the molecules, and the water flux in qualitatively different
ways,\cite{de2020water,li2024electric} and nonuniform fields generated by
charged tips produce yet other structures.\cite{ono2024water} Electric fields
also modify the thermodynamic and heat-transport properties of nanoconfined
water.\cite{vanzo2014nanoconfined,dang2022effect,guo2024molecular,yenigun2019electric} Fields of the order of 1~V/nm, as used here and in these
simulations,\cite{de2020water,li2024electric,vanzo2014nanoconfined,dang2022effect,guo2024molecular,yenigun2019electric}
are much stronger than those that are typically applied macroscopically, but comparable to the
local fields measured and computed at aqueous
interfaces\cite{xiong2020strong,hao2022can} and in electrochemical double
layers.\cite{bhattacharyya2021vibrational}

Most of these studies consider ideal, cylindrical nanotubes. It remains unclear whether the field-induced effects persist, are amplified, or are suppressed when the channel is deformed; that is, whether deformation and field act independently or are coupled. Machine learning (ML) offers a complementary route to explore such
multiparameter problems.
ML models trained on molecular simulation data have been used as
surrogates to predict the structure and transport of confined and
interfacial water at a fraction of the cost of new
simulations~\cite{guo2023prediction,li2025machine}. In this work, we address the coupling between deformation and field with molecular dynamics simulations of water confined in pristine, wrinkled, and kneaded CNTs of three diameters and two chiralities, under static fields applied along the tube axis and in the transverse plane. We combine the axial self-diffusion coefficient and the average number of HBs with the orientation of the water dipoles, the fraction of fourfold hydrogen-bonded molecules, the radial and pair structure, and oxygen-density maps. Finally, we train a neural network on the field-on simulations alone and show
that it recovers the zero-field diffusion of all nanotubes with a mean
relative error of 5.8\%, indicating that the transport of each channel is
largely encoded in its response to the field. These quantities show that the field orients the water dipoles in all geometries, but that only the pristine channels convert this orientation into an ordered, immobile water structure.

\section{Model and Methods}

\subsection{Computational Details}

All Molecular Dynamics (MD) simulations were carried out using the LAMMPS package \cite{plimpton1995fast}. The interactions in the system, composed of water molecules confined within carbon nanotubes, were described with a hybrid pair style. Long-range Coulombic interactions were treated via the particle-particle particle-mesh (PPPM) \cite{hockney1981computer} solver for TIP4P water, with a relative accuracy of $1.0 \times 10^{-4}$. Cross-interaction Lennard-Jones (LJ) parameters were determined using the Lorentz-Berthelot arithmetic mixing rules \cite{lorentz1881ueber,berthelot1898sur,rowley2012data,allen2017computer}.

Water molecules were kept rigid with the SHAKE algorithm,\cite{ryckaert1977numerical} which constrains the O--H bond length to 0.9572~\AA{} and the H--O--H angle to $104.52^\circ$ with a tolerance of $1.0 \times 10^{-4}$. Harmonic bond and angle terms (force constants of 1000~kcal/mol/\AA$^2$ and 1000~kcal/mol/rad$^2$) were defined only as required by LAMMPS; since the geometry is fixed by the constraints, they do not affect the dynamics.

The intermolecular interactions were parameterized as follows: water-water interactions were modeled using the rigid four-point TIP4P/2005 potential \cite{abascal2005general}. The parameters considered for the water model were defined and are shown in Table~\ref{tab_watermodels}. In this water model, the Lennard-Jones site is located on the oxygen atom, with parameters $\sigma$ and $\epsilon$. The charges of oxygen and hydrogen are $q_{O}$ and $q_{H}$, respectively. The TIP4P/2005 model places a negative charge $q_{M}$ at a point M at a distance $d_{OM}$ from the oxygen along the H-O-H bisector. The distance between the oxygen and hydrogen sites is $r_{OH}$. The angle formed between hydrogen, oxygen, and another hydrogen atom is given by $\theta_{HOH}$; water-carbon non-bonded interactions between the carbon atoms of the nanotube walls and the oxygen atoms of water were modeled via the LJ potential with \cite{werder2003water} $\epsilon_{\text{CO}} = 0.11831\text{ kcal/mol}$ and $\sigma_{\text{CO}} = 3.28218\text{ \AA}$, whereas carbon-hydrogen interaction parameters were set to zero ($\epsilon_{\text{CH}} = 0.0$, $\sigma_{\text{CH}} = 0.0$) consistent with standard hydrophobic models; and carbon-carbon (C–C) self-interactions  were described with the parameters of Hummer et al.,\cite{hummer2001water} with $\epsilon_{CC} = 0.086$~kcal/mol and $\sigma_{CC} = 3.4$~\AA{}. A cutoff of 10.0~\AA{} was used for the Lennard-Jones interactions and of 12.0~\AA{} for the real-space part of the Coulomb interactions.

\begin{table}[H]
    \centering
    \caption{Parameters of the TIP4P/2005 force field used for the water model.}
    \begin{tabular}{ c c }
        \hline
        $\epsilon_{OO}$ (kcal mol$^{-1}$) & 0.1852\\
        $\epsilon_{HH}$ (kcal mol$^{-1}$) & 0.0 \\
        $\sigma_{OO}$ (\AA) & 3.1589   \\
        $\sigma_{HH}$ (\AA) & 0.0   \\    
        $q_{O}$ (e) & 0.0   \\    
        $q_{H}$ (e) & 0.5564   \\    
        $q_{M}$ (e) & -1.1128  \\
        $d_{OM}$ (\AA) & 0.1546 \\    
        $r_{OH}$ (\AA) & 0.9572 \\        
        $\theta_{HOH}$ ($^{\circ}$) & 104.52 \\    
        \hline 
    \end{tabular}
    \label{tab_watermodels}
\end{table}

The simulation workflow was structured into three distinct stages: energy minimization, NVT equilibration, and data production. To prevent unphysical structural distortions, all carbon atoms of the nanotube walls were kept fixed throughout the simulations by setting the forces acting on them to zero. First, an initial energy minimization stage was executed using a conjugate gradient-style minimization scheme, with an energy tolerance of $1.0 \times 10^{-5}$, a force tolerance of $1.0 \times 10^{-7}$, and a maximum of $1000$ iterations. Following the system relaxation, the equations of motion were integrated via the Velocity Verlet algorithm \cite{swope1982computer} using a timestep of $\Delta t = 1.0\text{ fs}$. Initial thermal velocities were assigned to the water molecules according to a Maxwell-Boltzmann distribution at $300\text{ K}$. To optimize computational efficiency, neighbor list modifications were applied to completely exclude the calculation of non-bonded interactions between carbon atoms within the rigid tube. The system was then equilibrated in the canonical ($NVT$) ensemble at a target temperature of $300\text{ K}$. Water temperature was maintained at $300$~K through a Nosé-Hoover thermostat \cite{nose2002molecular,hoover1985canonical} with a damping parameter of $100\text{ fs}$ and a drag factor of $0.2$ to suppress initial temperature oscillations. The equilibration run was sustained for $5.0 \times 10^6$ steps (5~ns). The electric field (see below) was applied from the energy minimization onward, so that the water was equilibrated in the presence of the field.

\subsection{Nanotube Geometries and Deformation Framework}

We studied water confined in carbon nanotubes (CNTs) of different diameters and chiralities under the effect of an electric field, considering pristine tubes and two types of geometric deformation: kneaded (K) and wrinkled (W). Following the traditional $(n,m)$ notation for nanotube chirality, we selected three armchair ($n=m$) configurations, namely $(7,7)$, $(9,9)$, and $(12,12)$, as well as three zigzag ($m=0$) configurations: $(12,0)$, $(16,0)$, and $(21,0)$. The diameter of the CNTs can be given as a function of the indices $n$ and $m$ as $d= (\sqrt{3}/\pi)a\sqrt{n^2 +m^2 + nm}$, where $a=1.42$~\AA\ is the C-C bond length.

To investigate the effects of radial asymmetry on the diffusion of confined water, we deformed the nanotubes in two different ways. The kneaded nanotubes were produced by taking a pristine nanotube and uniformly squeezing it in the $y$ direction until it reached an elliptical cylindrical shape with an eccentricity of $0.8$. We defined the degree of deformation by the eccentricity of the ellipse, $e=\sqrt{1 - \alpha^2/\beta^2}$, where $\alpha$ and $\beta$ are the semi-minor and semi-major axes of the tube's cross-section, respectively. The wrinkled nanotubes were produced by randomly compressing the tube in the $y$ direction until non-uniform wrinkles formed. Although these wrinkles were created in a disorderly fashion, their small number ensured that the size distribution of the segments between wrinkles remained the same for nanotubes of the same diameter. On average, each nanotube was compressed at five different positions along the $z$-axis, with local eccentricity values ranging between $0.0$ and $0.8$. 

\begin{figure}[H]
  \begin{center}
  \includegraphics[width=6.4in]{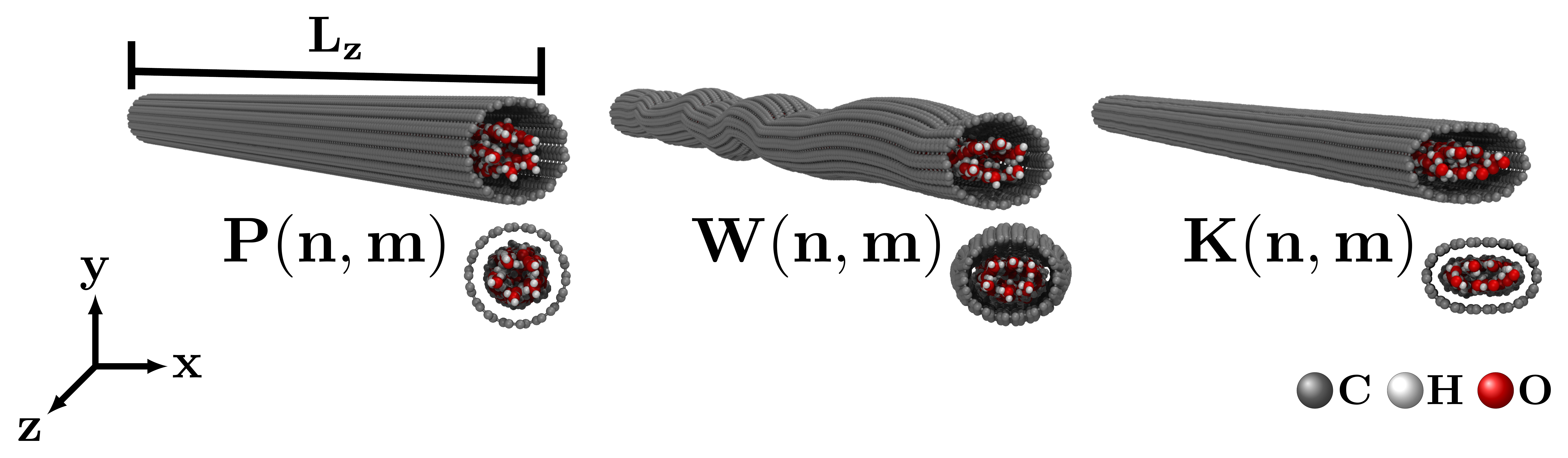}
  \end{center}
  \caption{Representative molecular dynamics snapshots of the single-walled carbon nanotubes (CNTs) investigated in this work under different structural configurations. From left to right: pristine $\text{P}(n,m)$, axially modulated or wrinkled $\text{W}(n,m)$, and uniformly compressed or kneaded $\text{K}(n,m)$ geometries. For each configuration, both the axial profile along the $z$-axis (top panels) and the corresponding cross-sectional projection in the $xy$-plane (bottom panels) are shown, highlighting the internal water molecule confinement. Carbon atoms are represented as gray spheres, oxygen as red, and hydrogen as white. The coordinate system indicates the lateral ($x, y$) and flow ($z$) directions.}
  \label{fig_cnt}
\end{figure}

Furthermore, for comparison purposes, pristine nanotubes were also studied. These un-deformed nanotubes are characterized by an eccentricity of $0.0$. The three types of nanotube configurations evaluated -- including both armchair and zigzag chiralities -- are denoted as pristine $\text{P}(n,m)$, wrinkled $\text{W}(n,m)$, and kneaded $\text{K}(n,m)$ (Figure \ref{fig_cnt}).

To calculate the water density, the excluded volume arising from the LJ interaction between carbon and oxygen atoms was taken into account. The number of water molecules was chosen to reproduce a pressure of
approximately 1~atm, as in our previous works \cite{mendoncca2019diffusion,mendoncca2020water,mendoncca2020water-2,mendoncca2023water}. The effective water density is given by $\rho = 4M/[\pi(d_t-\sigma_{CO})^2 L_z]$, where $M$ denotes the total mass of water within the channels and $L_z$ represents the nanotube length; it ranges from 0.72 to 0.90~g/cm$^3$ (Table~\ref{tab_CNTp}). Because this quantity depends on the choice of the excluded-volume diameter, Table~\ref{tab_CNTp} also lists the linear density $N_{\text{H}_2\text{O}}/L_z$. The CNTs feature diameters ($d_t$) between $0.94$ nm and $1.64$ nm, lengths ($L_z$) between $22.6$ nm and $124.0$ nm, and a water content ranging from 901 to 908 molecules (Table~\ref{tab_CNTp}). Deformed nanotubes were modeled with the exact same length and water mass as their equivalent pristine configurations. Periodic boundary conditions were applied in all three directions. The lateral ($xy$) dimensions of the simulation box were 40~\AA{} for the (7,7) and (12,0) nanotubes, 32~\AA{} for all (16,0) and (21,0) nanotubes, 200~\AA{} for W(9,9), K(9,9), and W(12,12), 40~\AA{} for K(12,12), 18~\AA{} for P(12,12), and 14~\AA{} for P(9,9). In the last two systems, the walls of neighboring periodic images are only a few \AA ngstr\"oms apart; since the carbon atoms are fixed and tube--tube interactions are excluded, this does not affect the nanotube structure, but the confined water also interacts, through the Lennard-Jones and long-range electrostatic terms, with the walls and water of the neighboring images. To test the effect of these narrow boxes, the simulations of P(9,9) at 0.34 and 0.68~V/nm and of P(12,12) at 1.02 and 1.36~V/nm under axial fields were repeated in a box with lateral dimensions of 40~\AA{}, with the same initial configuration and protocol; the field-induced ordering and arrest are reproduced (Table~S3). The elliptical cross section of K(12,12) is wider (19.4~\AA{}) than the 18~\AA{} box of the corresponding pristine tube, so that in such a box the tube would overlap its own periodic images; all K(12,12) simulations, including the zero-field reference, were therefore performed in a lateral box of 40~\AA{}.

\begin{table}[H]
    \centering
    \caption{Structural parameters and water content of the investigated pristine carbon nanotubes (CNTs): nominal diameter $d_t$, length $L_z$, effective density $\rho = 4M/[\pi(d_t-\sigma_{CO})^2 L_z]$, number of water molecules $N_{\text{H}_2\text{O}}$, and linear density $N_{\text{H}_2\text{O}}/L_z$. The water content and nanotube geometries are those of our previous works;\cite{mendoncca2020water,mendoncca2023water} the effective density depends on the choice of the excluded-volume diameter $\sigma_{CO}$, whereas the linear density does not.}
    \label{tab_CNTp}
    \begin{tabular}{cccccc}
        \toprule
        CNT & $d_{t}$ (nm) & $L_{z}$ (nm) & $\rho$ (g/cm$^{3}$) & $N_{\text{H}_2\text{O}}$ & $N_{\text{H}_2\text{O}}/L_z$ (nm$^{-1}$) \\ 
        \midrule
        (7,7)   & 0.95 & 123.5 & 0.72 & 901 & 7.3 \\
        (12,0)  & 0.94 & 124.0 & 0.74 & 901 & 7.3 \\
        (9,9)   & 1.22 & 50.7  & 0.86 & 908 & 17.9 \\
        (16,0)  & 1.25 & 50.6  & 0.80 & 908 & 17.9 \\
        (12,12) & 1.63 & 22.6  & 0.90 & 901 & 39.8 \\
        (21,0)  & 1.64 & 23.0  & 0.86 & 901 & 39.1 \\ 
        \bottomrule 
    \end{tabular}
\end{table}

\subsection{External Electric Field Coupling}

\begin{figure}[H]
  \begin{center}
  \includegraphics[width=6.4in]{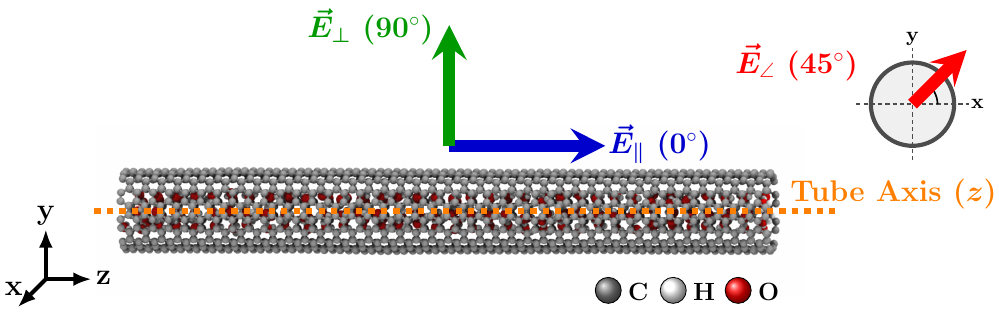}
  \end{center}
  \caption{Schematic representation of the computational setup for the
nanoconfined systems. A side-view snapshot of a (7,7) carbon nanotube
encapsulating water molecules is shown. The colored arrows define the three
orientations of the applied electric field $\vec{E}$: axial or parallel,
$\vec{E}_\parallel$ ($0^\circ$, blue), and transverse or perpendicular,
$\vec{E}_\perp$ ($90^\circ$, green), both defined with respect to the tube axis ($z$, dashed line); and planar tilted, $\vec{E}_\angle$ (red), applied in the transverse $xy$-plane at $45^\circ$ relative to the $x$-axis, as shown in the cross-sectional view (top right).}
  \label{fig_cntE}
\end{figure}

To investigate the combined effect of confinement and electric field, an
external, spatially uniform electric field was applied with the
\texttt{fix efield} command.\cite{plimpton2007lammps} This command adds the force $q_i\vec{E}_{\mathrm{app}}$ to every charged atom $i$ (Figure \ref{fig_cntE}). In the LAMMPS implementation of TIP4P, the negative charge of the massless site M is stored on the oxygen atom ($q = -1.113\,e$, with $q_{\mathrm{H}} = 0.556\,e$) and is displaced to M only by the TIP4P pair and long-range solvers; \texttt{fix efield} therefore applies the force of this charge at the oxygen position. Because the molecules are kept rigid (SHAKE), the external field acts on each molecule only through the net force and the torque, and the torque is that of an effective dipole $\vec{p}_{\mathrm{eff}} = q_{\mathrm{H}}(\vec{r}_{\mathrm{H}_1} + \vec{r}_{\mathrm{H}_2} - 2\vec{r}_{\mathrm{O}})$, which is parallel to the TIP4P/2005 dipole $\vec{\mu}$ and $|\vec{p}_{\mathrm{eff}}|/|\vec{\mu}| = 0.6515/0.4794 = 1.359$. The rotational dynamics in the applied field $\vec{E}_{\mathrm{app}}$ is thus exactly that of TIP4P/2005 water in an effective field
\begin{equation}
\vec{E} = 1.359\,\vec{E}_{\mathrm{app}},
\end{equation}
and the dipole--field interaction energy is $-\vec{\mu}\cdot\vec{E}$. Throughout this work, we report this effective field, which is the physically meaningful field acting on the TIP4P/2005 water. A dedicated command that places the force on the M site (\texttt{fix efield/tip4p}) is available in recent LAMMPS versions; using it with $\vec{E}_{\mathrm{app}} = \vec{E}$ is equivalent to the present setup.

The directionality of the electrostatic perturbation was controlled by orienting the field vector at three distinct configurations relative to the nanotube's principal axis ($z$). In the Axial Configuration ($\theta_z = 0^{\circ}$), the field was applied parallel to the tube axis, $\vec{E} = (0, 0, E_z)$, with applied values of $0.025$, $0.05$, $0.075$, and $0.1$~V/\AA{}, which correspond to effective fields of $E = 0.34$, $0.68$, $1.02$, and $1.36$~V/nm. In the Transverse Orthogonal Configuration ($\theta_z = 90^{\circ}$), the field was applied perpendicular to the tube axis, along $y$, $\vec{E} = (0, E_y, 0)$, with the same intensities. Finally, to explore non-axial directional symmetry breaking within the confinement cross-section, in the Transverse Planar Tilted Configuration the field was applied within the transverse $xy$-plane at an angle of $\phi = 45^{\circ}$ relative to the $x$-axis, $\vec{E} = (E_x, E_y, 0)$, with equal components along both lateral axes, $E_x = E_y = E/2$, where $E = 0.34$--$1.36$~V/nm is the same nominal intensity used for the other directions (applied components of $0.0125$--$0.05$~V/\AA{}). The magnitude of the 45$^\circ$ field is therefore $E/\sqrt{2}$, between 0.24 and 0.96~V/nm. Unless stated otherwise, field intensities are given as $E$, and the 45$^\circ$ results are plotted at the same nominal values as the other directions.

The rounding of the charges in the input files ($-1.113 + 2 \times 0.556$) leaves each water molecule with a small net charge of $-0.001\,e$. Under an applied field, this charge produces a net force of $10^{-3}\,e\,E_{\mathrm{app}}$ on each molecule, about 1\% of the characteristic thermal force $k_BT/\sigma_{\mathrm{OO}}$ at the strongest field. This force is far too weak to affect the local structure or orientation of the water, but it acts coherently on the whole water column. For transverse fields, it presses the column against the wall, which balances it. For axial fields, it pushes the column along the channel and, owing to the low friction of water on the smooth, rigid CNT wall, produces a steady collective translation of the whole column relative to the wall, which is much smaller without field or under transverse fields. The translation is plug-like: molecules in four radial shells of equal population are displaced by the same amount as the whole column, to within 1.5\% (Table~S2). All dynamical quantities reported here are computed relative to the center of mass of the confined water, so this collective translation does not enter the self-diffusion coefficients.

The field intensities are consistent with values widely adopted in molecular dynamics literature to achieve observable polarization and transport over simulation timescales without altering the structural integrity of the rigid confinement \cite{de2020water,guo2024molecular,vanzo2014nanoconfined,dang2022effect,li2024electric,yenigun2019electric}.

For each nanotube geometry, field direction, and field intensity, one simulation was performed (168 field-on systems). The zero-field ($E = 0$) reference simulations employ the same force field and nanotube geometries as our previous work:\cite{mendoncca2020water} the pristine (7,7), (12,0), (9,9), (16,0), (12,12), and (21,0) nanotubes, and the wrinkled and kneaded (9,9), (16,0), (12,12), and (21,0) nanotubes, except K(12,12), whose zero-field reference was simulated with the same protocol as the field-on runs (5~ns of equilibration and 5~ns of production, configurations every 50~ps) in the 40~\AA{} box described above. For the other (9,9), (16,0), (12,12), and (21,0) nanotubes, the zero-field production run lasted 5~ns after 5~ns of equilibration, with configurations stored every 10~ps; for the (7,7) and (12,0) nanotubes, it lasted 7~ns after 3~ns of equilibration, with configurations stored every 70~ps. All quantities reported here, with and without field, were computed from these trajectories with the same analysis procedures, described below. For the ten systems in which the axial diffusion is arrested or nearly arrested (P(9,9) and P(16,0) at all axial fields, and P(12,12) at 1.02 and 1.36~V/nm), a second, independent simulation was performed with the same protocol and different initial velocities; both runs are reported in Table~S1.

\subsection{Transport and Structural Analysis}

Upon reaching thermodynamic equilibrium, the timestep counter was reset, initiating a production run of $5\text{ ns}$ ($5.0 \times 10^6$ steps), during which the atomic coordinates were stored every 50~ps. During the production run, LAMMPS also computed the axial mean squared displacement (MSD) of the water molecules, relative to the center of mass (COM) of the confined water (\textit{compute msd com yes}),\cite{mendoncca2020water,mendoncca2020water-2} sampled every 300~fs from a single time origin. Because the nanotube walls restrict the motion of water in the radial
directions ($x$ and $y$), transport occurs essentially along the tube axis. The transport regime can be verified by the anomalous exponent $n$ extracted from the MSD: $\langle |z(t) - z(0)|^2 \rangle = A D_z t^n$, where $n=1$ confirms the pure Fickian regime.\cite{hummer2001water,mendoncca2019diffusion,de2020water,mendoncca2020water,mendoncca2020water-2,mendoncca2023water} The values of $n$, obtained from this MSD by a linear fit of $\log\,\mathrm{MSD}$ versus $\log t$ between 50 and 2500~ps, are reported for all systems in Figures~S3 and S4 of the Supporting Information. The axial self-diffusion coefficient ($D_z$) was extracted from the long-time Einstein relation\cite{einstein1905molekularkinetischen} for the $z$-component of the displacement:

\begin{equation}
    D_z = \lim_{t\to\infty} \frac{1}{2t}\,\big\langle |z_i(t) - z_i(0)|^2 \big\rangle
\end{equation}

\noindent where $z_i$ is the axial coordinate of the oxygen atom of molecule $i$ after removal of the center-of-mass displacement of the confined water. The angular brackets denote averages over all water molecules and over multiple time origins, taken from the stored configurations (every 50~ps; time origins up to 2.5~ns before the end of the run). The axial coordinates were unwrapped frame by frame relative to the median displacement of the water column in each frame; this is required because, under axial fields, the whole water column undergoes large collective axial displacements relative to the fixed wall (see External Electric Field Coupling), which are removed together with the COM drift. $D_z$ was obtained from the slope of a linear fit of the MSD for lags between 0.5 and 2.5~ns. The resulting values agree with those obtained from the MSD computed by LAMMPS (correlation coefficient 0.995 over all systems).

To characterize the structural arrangement of the confined water, we calculated the average number of hydrogen bonds (HB) per molecule. A hydrogen bond was defined according to standard geometric criteria: an oxygen–oxygen distance $d_{OO} \leq 3.50$ Å and an $OH\cdots O$ angle $\alpha \leq 30^{\circ}$, where $\alpha$ is the angle formed between the vectors $\vec{r}_{\text{OH}}$ and $\vec{r}_{\text{OO}}$ \cite{@10.1021/nl072385q}. These criteria were applied to water--water pairs, and the average number of hydrogen bonds per molecule, $\langle \mathrm{HB} \rangle$, and the fraction of molecules with four or more hydrogen bonds, $f_{\geq 4}$, were computed over all stored configurations of the production run. Additionally, oxygen density maps were computed to analyze the distribution of water in the $xy$ plane. The $xy$ plane was divided into square bins of 0.1~\AA{} in side length, and the number of oxygen atoms in each bin was accumulated over the trajectory. Each map is shown as
$\rho_O(x,y)/\rho_{O,\max}$, i.e., normalized by its own maximum, so that the
maps highlight the spatial distribution of water rather than absolute density
differences between systems.

The orientation of the water molecules was characterized by the angle $\theta_E$ between the dipole moment of each molecule, computed from the TIP4P/2005 charges, and the direction of the applied field; we report its average, $\langle\cos\theta_E\rangle$, and its distribution, $P(\cos\theta_E)$. The structure of the confined water was further described by the radial oxygen density around the tube axis, $\rho_O(r)$, and by the oxygen--oxygen pair distribution function, $g_{\mathrm{OO}}(r)$, normalized with the effective density $\rho = N/[\pi(d_t-\sigma_{CO})^2 L_z/4]$ used above.

Uncertainties were estimated by block averaging. For $\langle \mathrm{HB} \rangle$, $f_{\geq 4}$, and $\langle\cos\theta_E\rangle$, the production run was divided into five consecutive blocks of 1~ns; for $D_z$, the time origins were divided into five consecutive blocks, and $D_z$ was fitted separately in each block. Error bars correspond to the standard error of the five block values. These uncertainties reflect the statistical precision within a trajectory and do not include the variation between independent simulations; for the ten arrested or nearly arrested systems, this variation is shown by independent replicas in Table~S1.

\subsection{Machine Learning }
We used the data generated by the previously mentioned MD simulations to train a multilayer perceptron (MLP) neural network (NN) to predict the diffusion coefficient for $E=0$. The dataset consists of 168 samples for training and 14 for a final test, field-on and zero-field data, respectively. The inputs for our model are: nanotube diameter; chirality; geometry;
z-length, $E_x$, $E_y$ and $E_z$. The chirality and geometry were described
using a one-hot encoder. Zigzag and armchair nanotubes were encoded by (0,1)
and (1,0), respectively, while pristine, wrinkled, and kneaded geometries
were described as (1,0,0), (0,1,0), and (0,0,1), respectively.

The hyperparameters were optimized by using random search combined with the
$k$-fold cross-validation technique \cite{Bergstra2012,nguyen2025methodology, berrar2019cross}. For each trial, the following
hyperparameters were randomly sampled: the learning rate ($\eta$), batch size
(BS), number of epochs, the number of neurons per hidden layer, and the number of hidden layers. For each combination of hyperparameters, $k$-fold cross-validation was applied, splitting our training dataset into five partitions, followed by evaluation of the validation error for each fold. These tests were performed with different activation functions (ReLU, leaky ReLU, GELU,
$\tanh$, and sigmoid) and loss functions (MAE, MSE, and Huber loss). The models yielding the lowest average validation errors were then retrained using the entire training dataset and tested on the zero-field data.

Following the hyperparameter selection procedure described above, an NN was trained over 400 epochs, with the Leaky ReLU as the activation function for the three hidden layers, defined as \cite{geron2022hands}
\begin{equation}
    \mathrm{LeakyReLU}(x) = \max(\alpha x,\, x)
\end{equation}
where $\alpha=0.01$. We employed the Adam optimizer, $\eta=0.002242$, $\mathrm{BS}=20$ and the Huber loss function (Equation~\ref{huber}).\cite{terven2025comprehensive}

    \begin{equation}
	L_H=
	\begin{cases}
		\frac{1}{2}(y-\hat{y})^{2}, \ |y-\hat{y}|\leq\delta\\
		\left(|y-\hat{y}|-\frac{1}{2}\delta\right)\delta,\ \text{otherwise}
	\end{cases}
	\label{huber}
\end{equation}
where $\delta=1.0$. The number of neurons in the hidden layers is 45, 40, and 25. To satisfy the physical constraint $D_z\geq0$, we employed the softplus activation function in the output layer (equation \ref{softplus}), which ensures positive predictions\cite{goodfellow2016deep}. 
\begin{equation}
    f(x)=\ln(1+e^x)
    \label{softplus}
\end{equation}

\section{Results and Discussion}

\subsection{Pristine nanotubes: axial and transverse fields}

\begin{figure}[H]
  \begin{center}
  \includegraphics[width=5.4in]{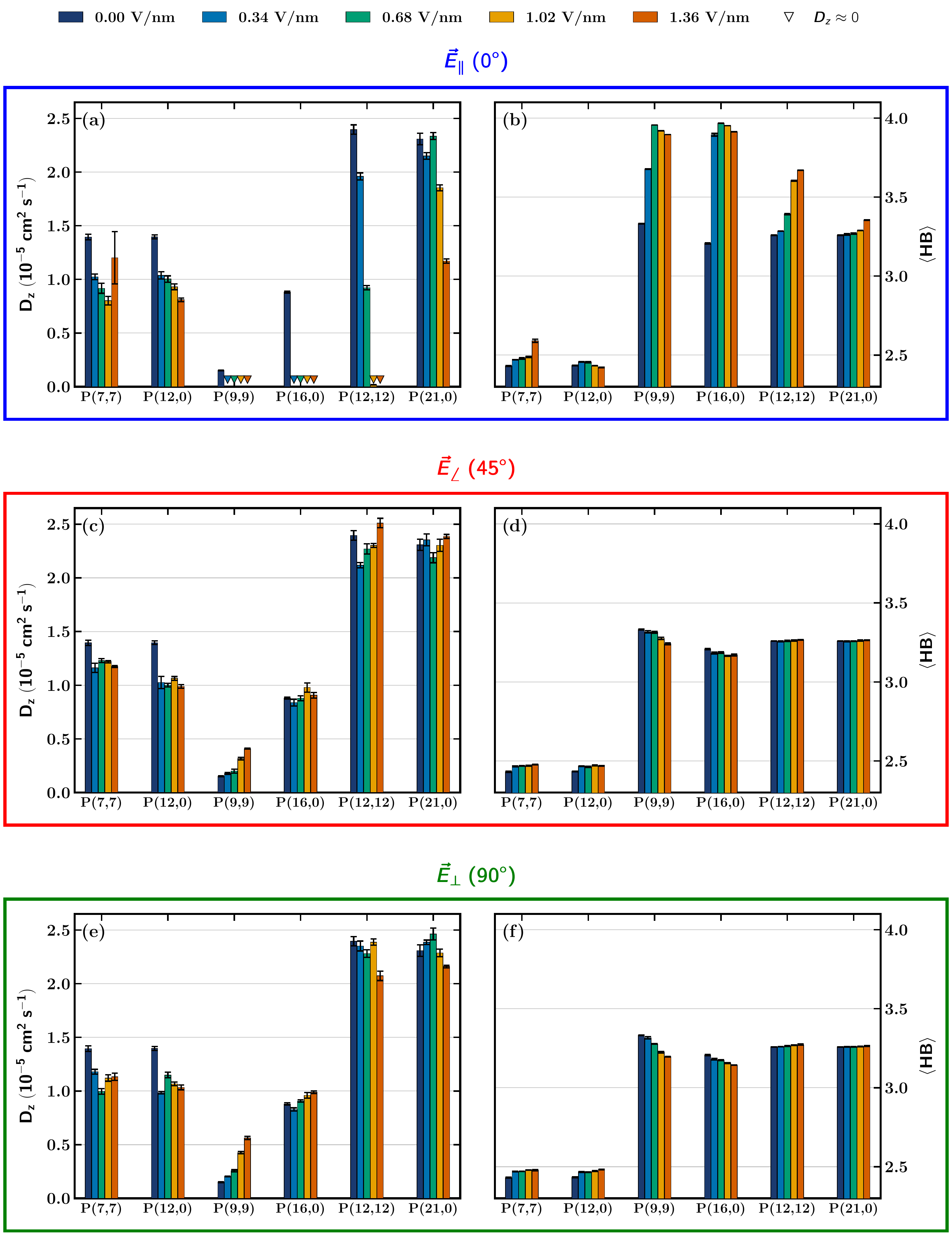}
  \end{center}
    \caption{Axial self-diffusion coefficient, $D_z$ (left), and average number of hydrogen bonds per molecule, $\langle \mathrm{HB} \rangle$ (right), of water confined in the pristine nanotubes as a function of the field intensity, for fields applied at (a,b) $0^\circ$, (c,d) $45^\circ$, and (e,f) $90^\circ$. The zero-field values were computed from zero-field simulations with the same model and geometries (Ref.~\citenum{mendoncca2020water}). Error bars correspond to the standard error over five blocks (see Model and Methods). Downward triangles at the base of the bars mark $D_z < 0.05 \times 10^{-5}$~cm$^2$/s (water arrested along the channel), which is not visible on the linear scale; these values are listed in Table~S1.}
  \label{fig_combined_pristine_diffusion_hbond_3x2}
\end{figure}

Figure~\ref{fig_combined_pristine_diffusion_hbond_3x2} shows the axial self-diffusion coefficient and the average number of hydrogen bonds per molecule for the six pristine nanotubes. Without a field, the diffusion coefficients reproduce the nonmonotonic dependence on diameter and chirality reported before:\cite{mendoncca2020water,mendoncca2023water} water is fastest in the largest tubes, P(12,12) and P(21,0) ($D_z \approx 2.3$--$2.4 \times 10^{-5}$~cm$^2$/s), slowest in P(9,9) ($0.15 \times 10^{-5}$~cm$^2$/s), and intermediate in P(16,0) and in the narrowest tubes, P(7,7) and P(12,0). In the narrow tubes, each molecule forms on average 2.4 HBs, whereas in the wider tubes $\langle \mathrm{HB} \rangle = 3.2$--$3.3$.

The response to the field depends strongly on its direction. An axial field (Figure~\ref{fig_combined_pristine_diffusion_hbond_3x2}a,b)
arrests the axial diffusion in P(16,0) already at 0.34~V/nm and in P(9,9) at
$E \geq 0.68$~V/nm: the axial MSD saturates at a plateau of
0.02--0.08~\AA$^2$, i.e., the molecules only vibrate about fixed positions, as
in a solid ($D_z < 7 \times 10^{-10}$~cm$^2$/s in two independent runs;
Table~S1), and the anomalous exponent drops from $n \approx 0.8$--$1.0$ to
$n \approx 0$--$0.1$ (Figure~S3), indicating that the water no longer diffuses
along the channel. In P(9,9) at 0.34~V/nm, the water is not yet arrested but
is already strongly slowed down: $D_z$ falls by more than two orders of
magnitude, to about $5 \times 10^{-9}$~cm$^2$/s, with $n \approx 0.3$
(Table~S1). At the same time, $\langle \mathrm{HB} \rangle$ increases from
3.2--3.3 to 3.7--4.0. In P(12,12), the same behavior appears only at stronger
fields: $D_z$ decreases from 2.40 to 0.92 at 0.68~V/nm and by two to four
orders of magnitude at 1.02--1.36~V/nm (Table~S1), while
$\langle \mathrm{HB} \rangle$ increases from 3.26 to 3.67. In P(21,0), which
has almost the same diameter as P(12,12), the axial field only halves $D_z$, to
$1.17 \times 10^{-5}$~cm$^2$/s at 1.36~V/nm, with a small increase of
$\langle \mathrm{HB} \rangle$ to 3.35. In the narrowest tubes, the effect is
moderate: $D_z$ decreases by up to about 40\% and $\langle \mathrm{HB} \rangle$
changes little. Because water in these tubes is subdiffusive ($n < 1$,
Figure~S3), their $D_z$ values depend on the time window of the fit and should
be read as effective diffusion coefficients. For P(7,7) at 1.36~V/nm, the
block values of $D_z$ drift during the run (from 1.7 to
$0.4 \times 10^{-5}$~cm$^2$/s) and the anomalous exponent is poorly defined, so
this value should be regarded as uncertain rather than as a recovery of the
diffusion.

Transverse fields have a much weaker effect (Figure~\ref{fig_combined_pristine_diffusion_hbond_3x2}c--f). For the 45$^\circ$ and 90$^\circ$ fields, $D_z$ and $\langle \mathrm{HB} \rangle$ of the wider tubes remain close to the zero-field values. The exception is P(9,9), in which a transverse field increases $D_z$ from 0.15 to $0.41 \times 10^{-5}$~cm$^2$/s (45$^\circ$) and to $0.56 \times 10^{-5}$~cm$^2$/s (90$^\circ$) at the highest field, while $\langle \mathrm{HB} \rangle$ decreases from 3.33 to 3.24 and 3.20, respectively. A weaker version of the same trend is observed in P(16,0) at 90$^\circ$. Thus, the axial field slows water down by strengthening the HB network, whereas the transverse field accelerates the most structured water by weakening it, in agreement with earlier simulations of water in CNTs under directional fields.\cite{de2020water,li2024electric} Note that, in our setup, the 45$^\circ$ field lies in the transverse plane and has no axial component; its effect is therefore similar to that of the 90$^\circ$ field, with a slightly smaller projection of the dipoles on the field direction.

\begin{figure}[H]
	\begin{center}
		\includegraphics[width=6.4in]{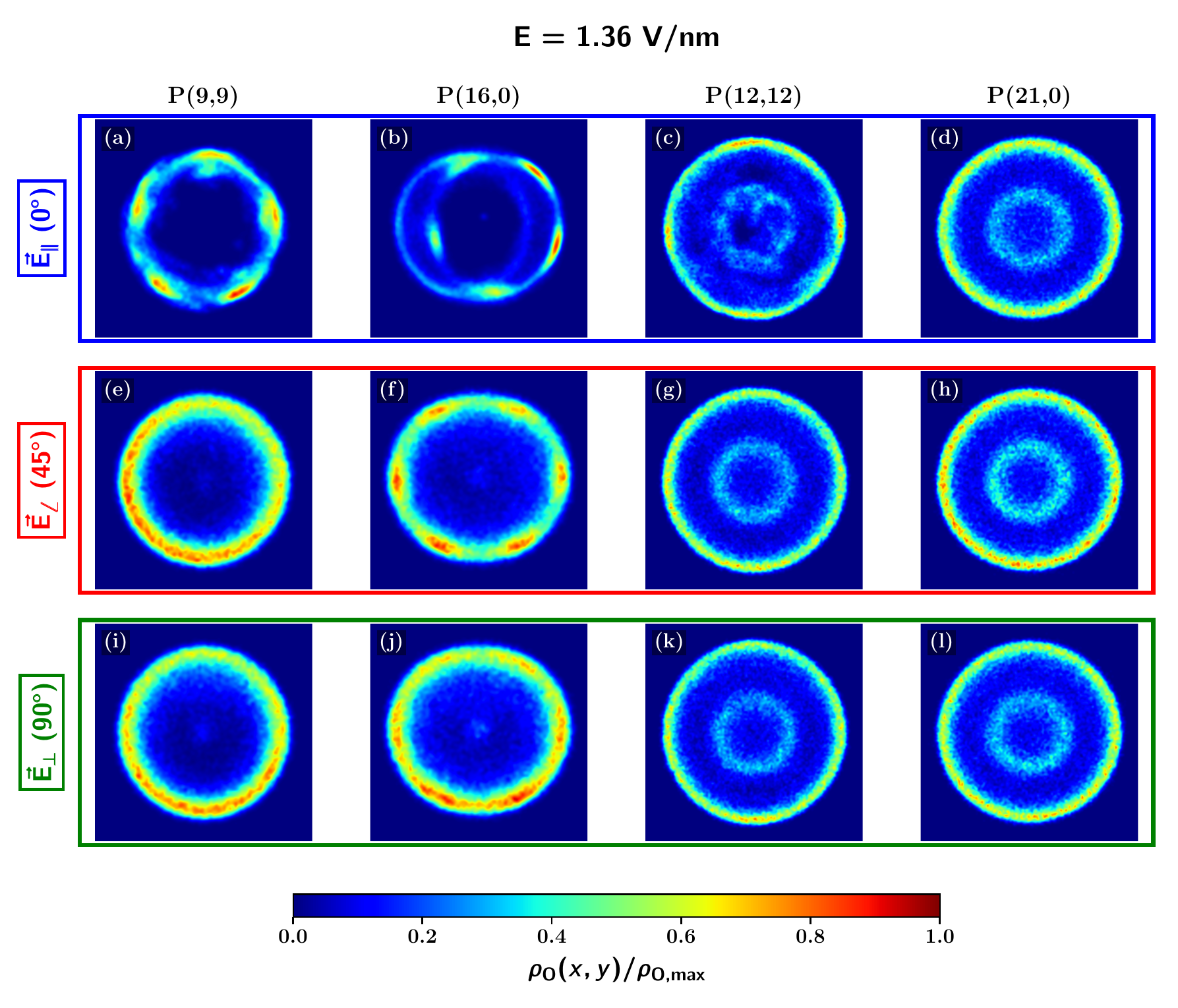}
	\end{center}
\caption{Representative oxygen-density maps, $\rho_O(x,y)/\rho_{O,\max}$, in the $xy$ plane for the pristine (a,e,i) P(9,9), (b,f,j) P(16,0), (c,g,k) P(12,12), and (d,h,l) P(21,0) nanotubes at $E = 1.36$~V/nm, for fields applied at $0^\circ$ (a--d), $45^\circ$ (e--h), and $90^\circ$ (i--l). Each map is normalized by its own maximum; dark blue and red regions correspond to low and high oxygen densities, respectively. In the arrested states of P(9,9) and P(16,0), the water is frozen and does not sample all positions during the run; the maps therefore show the specific ordered arrangement of each trajectory, including small lateral offsets ($\approx 0.5$~\AA{}) of different segments of the ice column, which appear as overlapping rings in the projection. The complete set of intensities and nanotubes is shown in Figure~S1.}     
	\label{fig_maps-pristine}
\end{figure}

The oxygen-density maps (Figure~\ref{fig_maps-pristine}) show the structural counterpart of these trends. Under the axial field, the uniform annular distribution of water in P(9,9) and P(16,0) breaks into a small number of high-density sites, the signature of an ordered arrangement of the molecules, and the water layer near the wall of P(12,12) becomes more structured. Under transverse fields, the maps keep the annular shape observed without field, with a mild asymmetry along the field direction.

\subsection{Dipole orientation and field-induced ordering}

\begin{figure}[H]
	\begin{center}
		\includegraphics[width=5.4in]{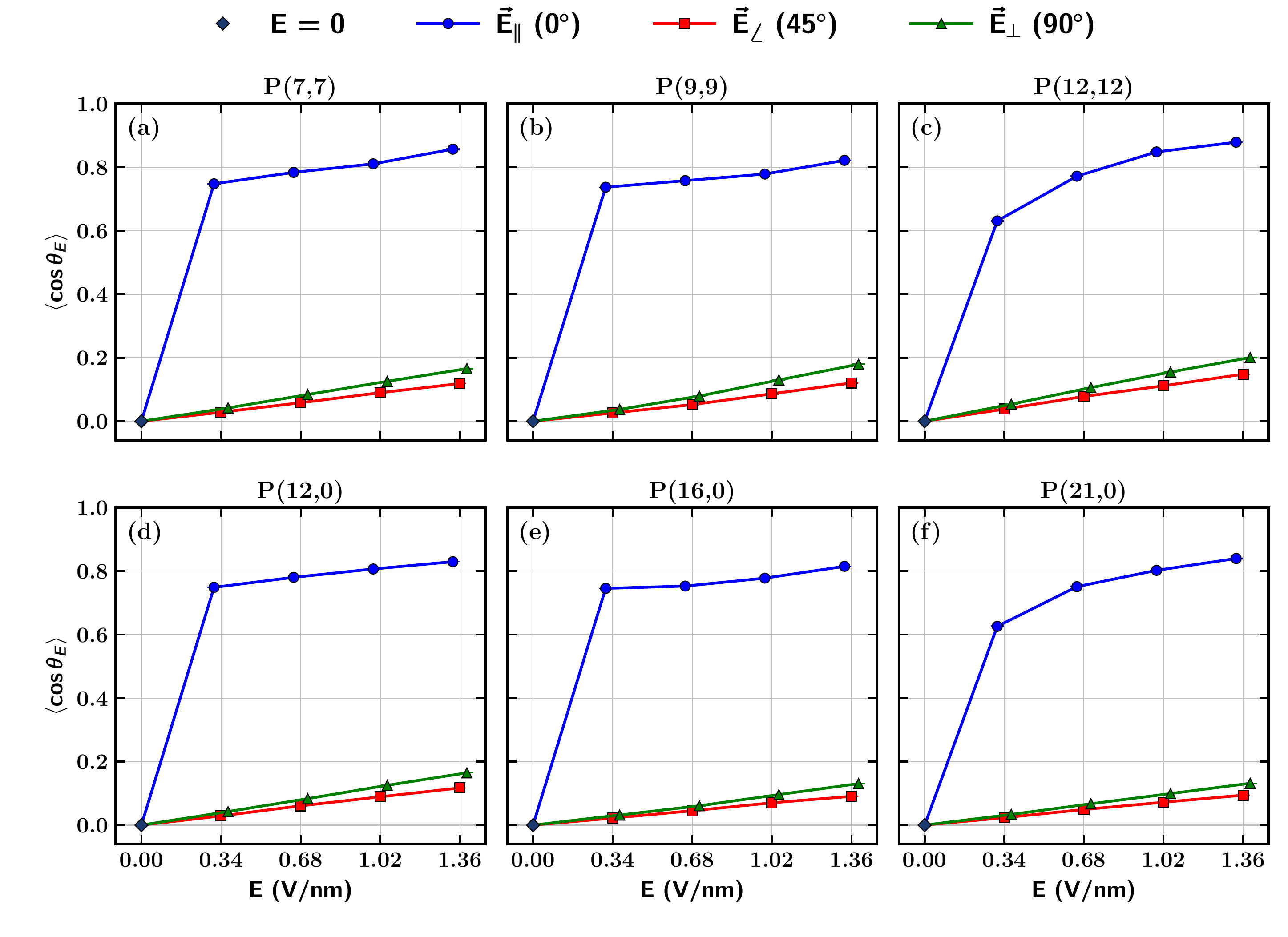}
	\end{center}
	\caption{Average orientation of the water dipoles with respect to the applied field, $\langle\cos\theta_E\rangle$, in the pristine armchair (a) P(7,7), (b) P(9,9), (c) P(12,12) and zigzag (d) P(12,0), (e) P(16,0), (f) P(21,0) nanotubes, as a function of the field intensity, for fields applied at $0^\circ$ (blue circles), $45^\circ$ (red squares), and $90^\circ$ (green triangles). The zero-field value (dark-blue diamond) is zero by definition. Error bars (standard error over five 1-ns blocks) are smaller than the symbols.}
	\label{fig_dipole_orientation}
\end{figure}

The mechanism behind the axial arrest is revealed by the orientation of the water dipoles (Figure~\ref{fig_dipole_orientation}). An axial field of 0.34~V/nm already aligns the dipoles along the channel, with $\langle\cos\theta_E\rangle = 0.63$--$0.75$ in all pristine tubes, and $\langle\cos\theta_E\rangle$ reaches 0.82--0.88 at 1.36~V/nm. The corresponding interaction energy between the water dipoles and the field, $-\langle\vec{\mu}\cdot\vec{E}\rangle$, is $-1.2$ to $-1.3$~kcal/mol per molecule at 1.36~V/nm, i.e., about $2\,k_BT$. In contrast, transverse fields of the same nominal intensity produce $\langle\cos\theta_E\rangle \leq 0.20$ and interaction energies below 0.31~kcal/mol in absolute value. The confinement thus hinders the alignment of the dipoles within the transverse plane, and the transverse field cannot polarize the water as effectively as the axial one.

Orientation alone does not explain the arrest, since the dipoles are similarly aligned in all tubes, including those in which water continues to diffuse. The difference lies in how the HB network responds to the alignment. In P(9,9) and P(16,0), the fraction of molecules with four HBs increases from about 0.4 without field to 0.89--0.97 under axial fields (from 0.34~V/nm in P(16,0) and 0.68~V/nm in P(9,9); Figure~S6). At 1.36~V/nm, the water also contracts radially toward a well-defined layer, the first peak of $g_{\mathrm{OO}}(r)$ becomes narrow and two to three times higher, and well-defined secondary peaks appear (Figures~S8 and S9). At the same field, the distribution of dipole orientations splits into two narrow peaks near $\cos\theta_E \approx 0.78$ and 0.88, which are reproduced in every 1-ns block of the trajectory and indicate two inequivalent molecular positions in the ordered structure (Figure~S7). These features identify the field-induced arrest as the formation of an ice-like water structure in which the dipoles are aligned along the field, as also reported for axial fields in armchair CNTs of similar diameters.\cite{winarto2015structures} In P(12,12), the fraction of fourfold-bonded molecules increases more gradually (from 0.41 to 0.66), consistent with the arrest at stronger fields, whereas in P(21,0) it changes only from 0.41 to 0.46. Without field, P(9,9) already presents a small net axial polarization ($\langle\cos\theta_z\rangle = -0.14$) and the most structured water among the pristine tubes, which helps explain why it orders at the weakest field.

The difference between the two nanotubes of $\approx 1.6$~nm, P(12,12) and P(21,0), suggests that chirality also matters for the ordering, as reported for confined water at low temperature.\cite{mendoncca2020water-2} This difference is not caused by the narrower lateral box of P(12,12) (18~\AA{}, against 32~\AA{} for P(21,0)): in a lateral box of 40~\AA{}, P(12,12) shows the same ordering and arrest at 1.02 and 1.36~V/nm (Table~S3). The same test for P(9,9), together with the agreement between P(9,9) and P(16,0), whose lateral boxes differ by more than a factor of two, shows that the ordering of the 1.2--1.25~nm tubes is not an artifact of the lateral periodicity either.

\subsection{Deformed nanotubes}

\begin{figure}[H]
	\begin{center}
		\includegraphics[width=5.4in]{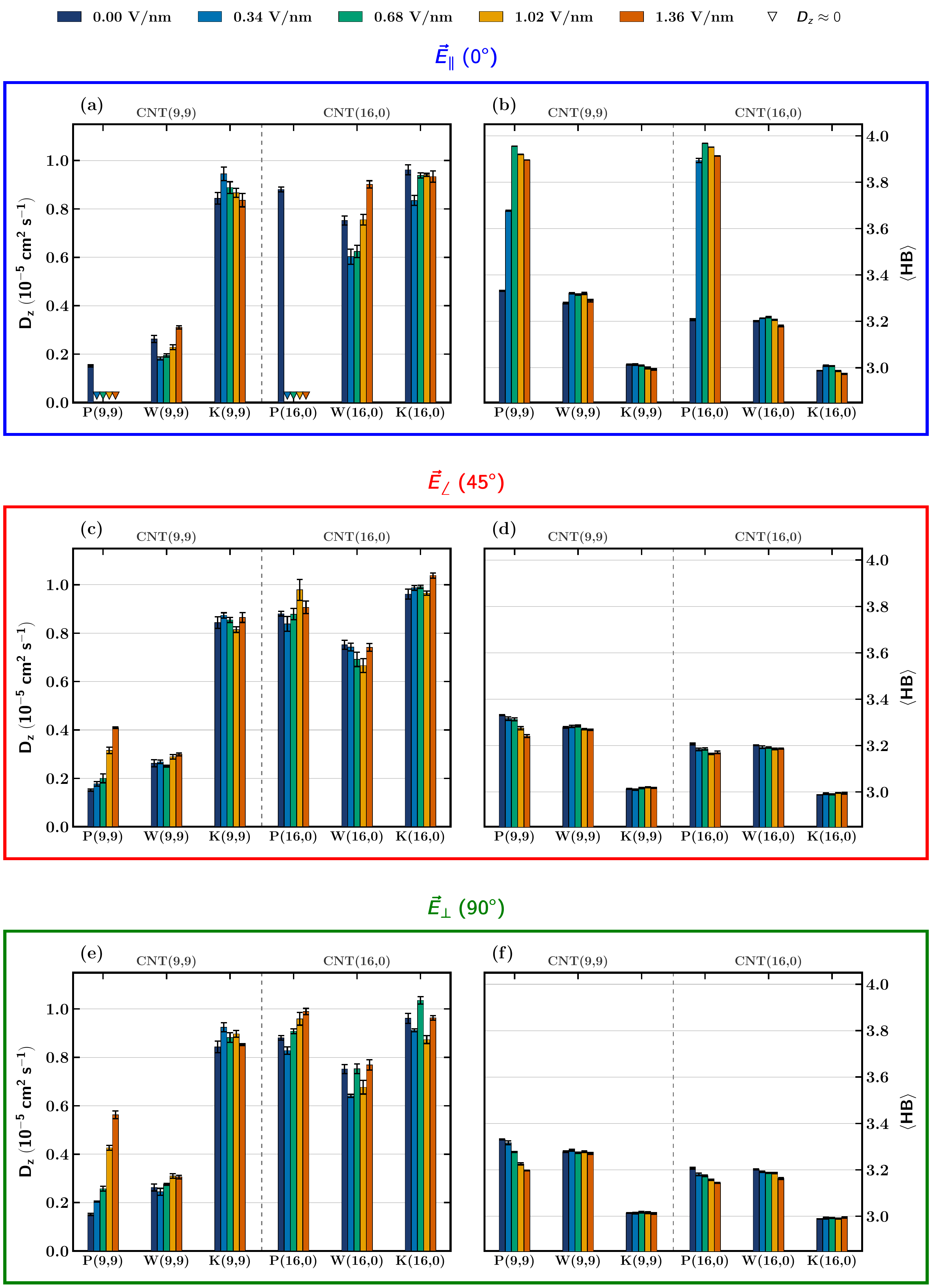}
	\end{center}
	\caption{Axial self-diffusion coefficient, $D_z$ (left), and average number of hydrogen bonds per molecule, $\langle \mathrm{HB} \rangle$ (right), for the pristine (P), wrinkled (W), and kneaded (K) states of the (9,9) and (16,0) nanotubes as a function of the field intensity, for fields applied at (a,b) $0^\circ$, (c,d) $45^\circ$, and (e,f) $90^\circ$. Zero-field values, error bars, and triangles as in Figure~\ref{fig_combined_pristine_diffusion_hbond_3x2}.}    
	\label{fig_figure_small_CNT_9x9_16x0}
\end{figure}

\begin{figure}[H]
	\begin{center}
		\includegraphics[width=5.4in]{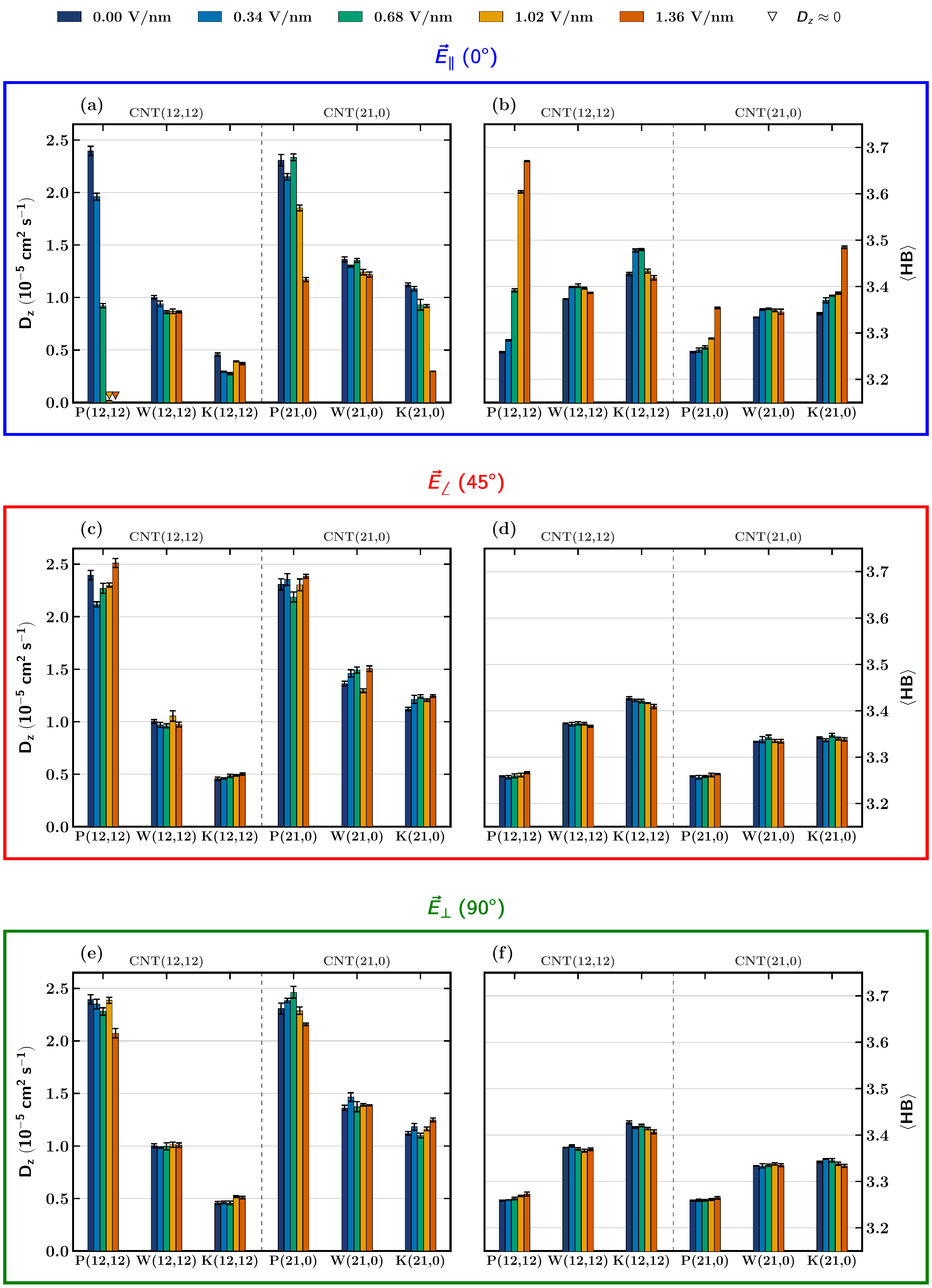}
	\end{center}
	\caption{Same as Figure~\ref{fig_figure_small_CNT_9x9_16x0} for the (12,12) and (21,0) nanotubes.}    
	\label{fig_figure_large_CNT_12x12_21x0}
\end{figure}

Figures~\ref{fig_figure_small_CNT_9x9_16x0} and \ref{fig_figure_large_CNT_12x12_21x0} compare the pristine, wrinkled, and kneaded states of the (9,9), (16,0), (12,12), and (21,0) nanotubes. Without a field, deformation changes the mobility of the confined water in a diameter-dependent way: in the (9,9) tube, deformation accelerates the water ($D_z$ = 0.15, 0.26, and $0.84 \times 10^{-5}$~cm$^2$/s for P, W, and K), whereas in the larger (12,12) and (21,0) tubes it slows it down (from 2.3--2.4 in P to 1.0--1.4 in W and 0.46--1.12 in K), as discussed in our previous work.\cite{mendoncca2020water,mendoncca2020water-2}

\begin{figure}[H]
	\begin{center}
		\includegraphics[width=6.4in]{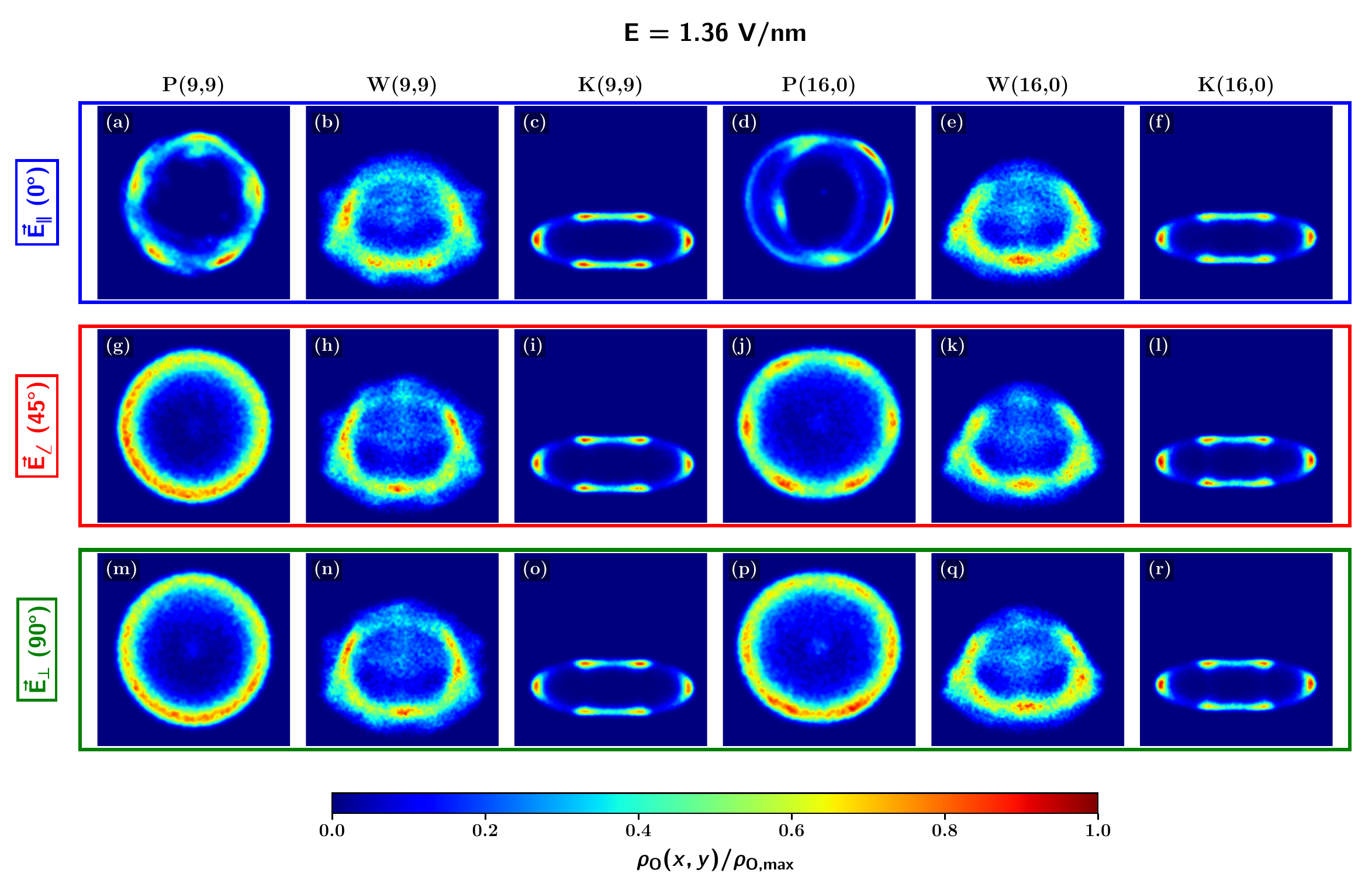}
	\end{center}
	\caption{Representative oxygen-density maps, $\rho_O(x,y)/\rho_{O,\max}$, in the $xy$ plane for the pristine (P), wrinkled (W), and kneaded (K) states of the (9,9) and (16,0) nanotubes at $E = 1.36$~V/nm, for fields applied at $0^\circ$ (a--f), $45^\circ$ (g--l), and $90^\circ$ (m--r). Each map is normalized by its own maximum; dark blue and red regions correspond to low and high oxygen densities, respectively. The maps of the arrested pristine tubes should be read as in Figure~\ref{fig_maps-pristine}. The complete set, including the (12,12) and (21,0) nanotubes, is shown in Figure~S2.}     
	\label{fig_maps-deformation}
\end{figure}

Under an axial field, the deformed tubes behave very differently from the pristine ones. None of the wrinkled or kneaded (9,9) and (16,0) tubes shows the field-induced arrest: $D_z$ remains between 0.18 and $1.0 \times 10^{-5}$~cm$^2$/s at all intensities, and $\langle \mathrm{HB} \rangle$ changes by less than 0.05. The same holds for W(12,12) and W(21,0). Kneading produces only partial effects in the larger tubes: $D_z$ of K(21,0) decreases from 1.12 to $0.30 \times 10^{-5}$~cm$^2$/s at 1.36~V/nm, with an increase of $\langle \mathrm{HB} \rangle$ from 3.34 to 3.48, and the axial field reduces $D_z$ of K(12,12) moderately, from 0.46 to 0.28--0.39, with only small changes of $\langle \mathrm{HB} \rangle$ (3.42--3.48, against 3.43 without field) and of the fraction of fourfold-bonded molecules (0.49--0.53, against 0.50). Transverse fields leave the deformed tubes essentially unchanged. The oxygen-density maps (Figure~\ref{fig_maps-deformation}) confirm that the axial field does not reorganize the water in the deformed (9,9) and (16,0) tubes: the distributions of the wrinkled and kneaded tubes keep the shape imposed by the deformed walls for all field directions.

\begin{figure}[H]
	\begin{center}
		\includegraphics[width=5.4in]{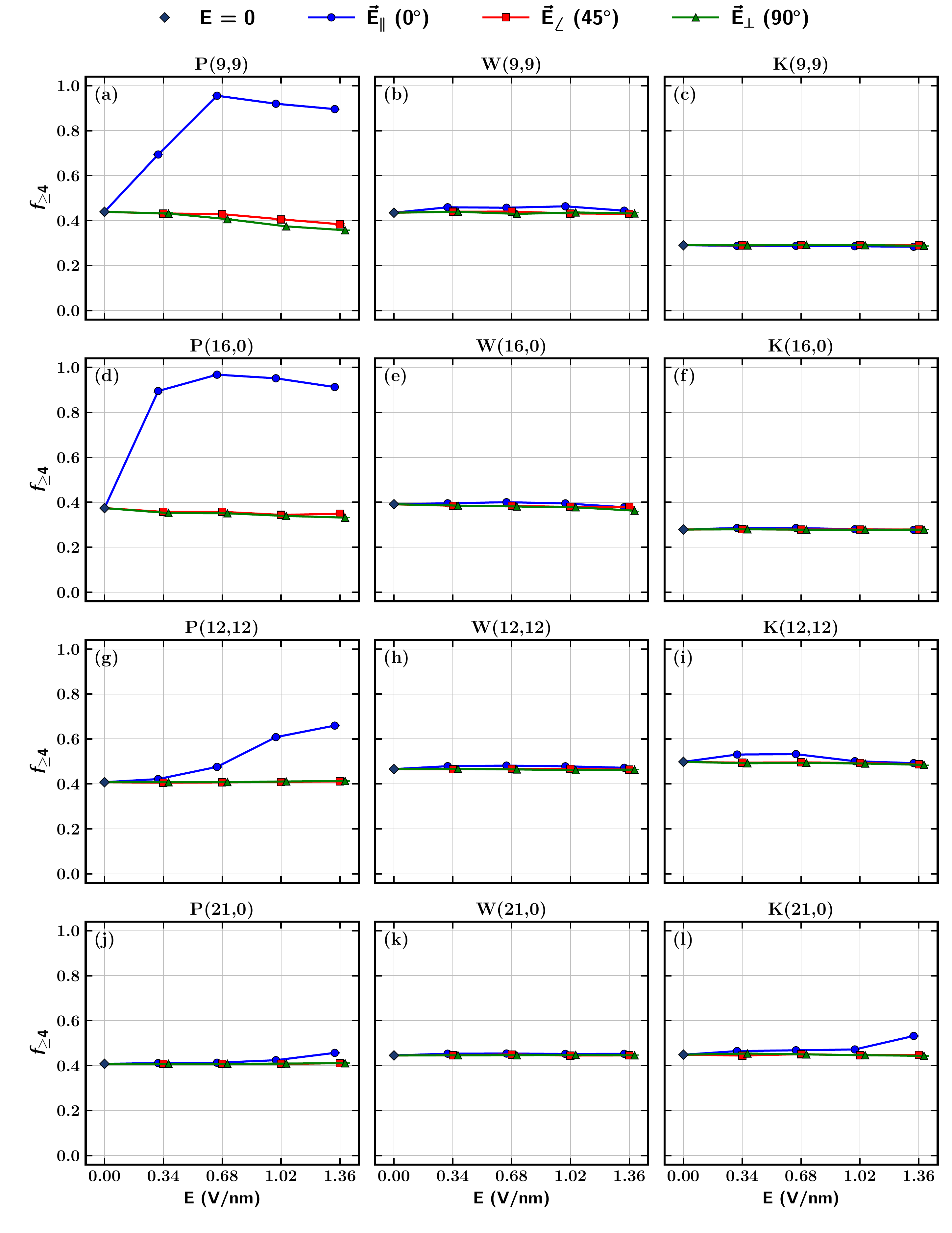}
	\end{center}
	\caption{Fraction of water molecules with four or more hydrogen bonds, $f_{\geq 4}$, for the pristine (P), wrinkled (W), and kneaded (K) states of the (a--c) (9,9), (d--f) (16,0), (g--i) (12,12), and (j--l) (21,0) nanotubes, as a function of the field intensity, for fields applied at $0^\circ$ (blue circles), $45^\circ$ (red squares), and $90^\circ$ (green triangles). The zero-field value is shown as a dark-blue diamond. Error bars (standard error over five 1-ns blocks) are smaller than the symbols.}
	\label{fig_hb4_deformation}
\end{figure}

The suppression of the ordering is not caused by a weaker response of the dipoles. The axial field aligns the water in the deformed tubes as much as in the pristine ones, with $\langle\cos\theta_E\rangle = 0.79$--$0.85$ at 1.36~V/nm (Figure~S5). What changes is the HB network: in all wrinkled and kneaded tubes, the fraction of fourfold-bonded molecules remains between 0.28 and 0.53 for every field direction and intensity (Figure~\ref{fig_hb4_deformation}), in contrast with the jump to 0.89--0.97 in P(9,9) and P(16,0). The irregular cross-section of the deformed tubes is incompatible with the regular, ice-like arrangement that the pristine (9,9) and (16,0) tubes exhibit, so the polarized water remains liquid-like and mobile. In other words, deformation decouples the orientation of the water dipoles from the structural ordering, and with it from the arrest of diffusion.

These results show that the combination of field direction and channel geometry provides two complementary tools to control the mobility of confined water. In a pristine channel of $\approx 1.2$~nm, an axial field of 0.34~V/nm switches the axial diffusion off, and a transverse field of 1.36~V/nm increases it nearly fourfold; in a deformed channel of the same diameter, the same fields leave the diffusion essentially unchanged.

\subsection{Prediction of the zero-field diffusion by machine learning}

\begin{figure}[H]
  \centering
  \includegraphics[width=6.4in]{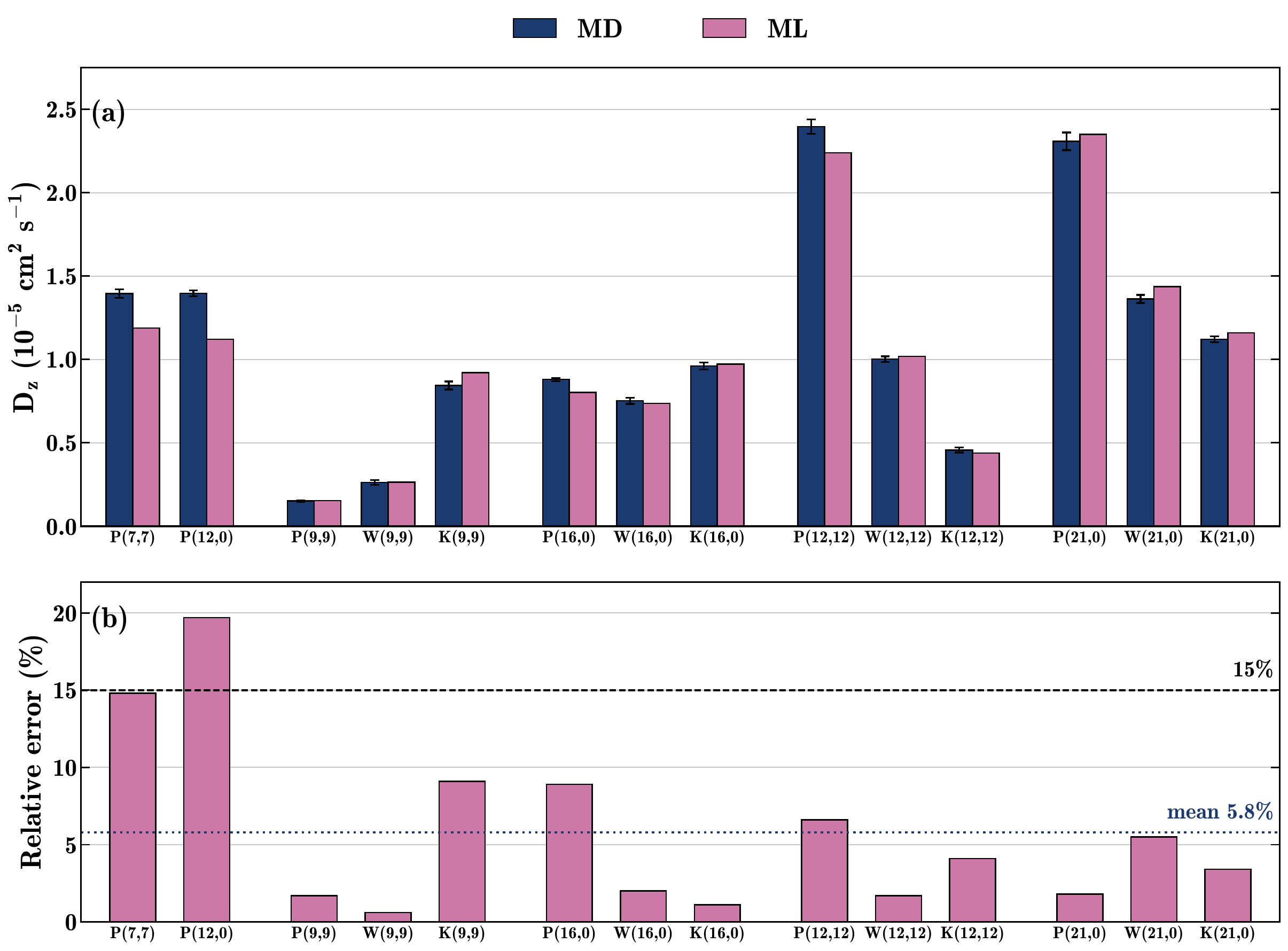}
  \caption{Zero-field axial self-diffusion coefficient of water confined in the
  pristine (P), wrinkled (W), and kneaded (K) nanotubes, obtained from MD and
  predicted by the neural network trained only on the field-on simulations.
  (a) $D_z$ from MD (navy, with the standard error over five blocks) and
  from the network (lilac); the nanotubes are grouped by diameter, with P, W, and K
  in this order. (b) Relative error of the prediction; the dashed line marks 15\%
  and the dotted line the mean error (5.8\%). The values are listed in
  Table~\ref{tab:ml}.}
  \label{fig:ml}
\end{figure}

Figure~\ref{fig:ml} and Table~\ref{tab:ml} compare the zero-field diffusion
coefficients obtained by MD with those predicted by the neural network (NN)
trained only on the field-on simulations. The network model reproduces $D_z$ within
15\% for 13 of the 14 nanotubes, with a mean relative error of 5.8\% (median
3.7\%), a mean absolute error of $0.07\times10^{-5}$~cm$^2$/s, and
$R^2 = 0.97$. It also captures the main features of the zero-field data
discussed above: the nonmonotonic dependence on diameter, with the slowest
water in P(9,9) and the fastest in P(12,12) and P(21,0); and the opposite
effect of deformation in the (9,9) tube, where wrinkling and kneading
accelerate the water, and in the larger tubes, where they slow it down.

Since no zero-field system is in the training set, the model must infer the
$E \to 0$ limit from the field dependence of each tube. This is possible
because transverse fields, which make up two-thirds of the dataset, change
$D_z$ only weakly in most tubes (Section~3.1), so the zero-field value lies
close to the transverse-field data.

The largest deviations occur for the narrowest pristine tubes. For P(12,0),
the model underestimates $D_z$ by 20\% (1.12 against
$1.40\times10^{-5}$~cm$^2$/s), and for P(7,7) by 14.8\%. In these tubes, the
water is subdiffusive, so the values of $D_z$ used in training are effective
coefficients that depend on the fit window. In addition, the axial field
lowers $D_z$ by up to about 40\% in these tubes (Section~3.1), a reduction
that the model partly carries over to $E = 0$. This deviation does not depend
on the details of the model: in all configurations tested, with different
architectures, activation functions, and loss functions, the error for
P(12,0) remained between 19.7 and 23.1\% (Tables~S4--S6).

These results show that the zero-field diffusion of each nanotube is largely
encoded in its response to the field. The model, however, is trained and
tested on the same 14 nanotubes. It therefore predicts the zero-field limit
of known tubes rather than the diffusion in an unseen geometry. In a preliminary test in which all data of the wrinkled or the kneaded (16,0) tube were left out of training, the network still recovers the zero-field diffusion of the excluded tube with errors of 0.2\% and 2.5\%, although it reproduces its field-on values only on average (mean errors of 7.2\% and 4.3\%; Tables~S7 and S8 and Figure~S10). Within this
scope, the Huber loss (Equation~\ref{huber}) averaged over the validation sets of the
five folds of the cross-validation is small, $0.011 \pm 0.005$, indicating that the network does not strongly overfit the training data.

We emphasize that the purpose of the model is not to replace the zero-field
simulations: predicting $D_z$ at $E = 0$ for a given nanotube requires its
twelve field-on simulations, which are more costly than the single zero-field
run they replace. Rather, the model tests how much information about the
unperturbed transport is contained in the response of the confined water to
the field. That a network with no access to zero-field data recovers both
the nonmonotonic dependence on diameter and the opposite effects of
deformation indicates that these intrinsic features persist under the field
and are encoded in how $D_z$ varies with its direction and intensity.
Conversely, the systematic deviation for P(12,0) identifies the regime in
which this encoding breaks down: the subdiffusive water of the narrowest
tubes. Extending this test to all nanotubes, in particular to those with a strong response to the field, would be the next step toward using it to reduce the number of simulations needed to map
such systems.

\begin{table}[H]
  \centering
  \caption{Zero-field axial self-diffusion coefficient, $D_z$
($10^{-5}$~cm$^2$/s), obtained from MD and predicted by the neural network
(ML), with the absolute, $|\Delta D_z| = |D_z^{\mathrm{ML}} -
D_z^{\mathrm{MD}}|$, and relative errors of the prediction. The model has
three hidden layers of 45, 40, and 25 neurons with LeakyReLU activation, a
softplus output layer, and was trained with the Huber loss ($\delta = 1.0$)
and the Adam optimizer (learning rate $\eta = 0.002242$, batch size 20,
400 epochs). Errors were computed from the unrounded values. $R^2 = 0.97$.}
  \label{tab:ml}
  \begin{tabular}{ccccc}
    \toprule
    CNT & $D_z^{\mathrm{MD}}$ & $D_z^{\mathrm{ML}}$ & $|\Delta D_z|$ & Error (\%) \\
    \midrule
    P(7,7) & 1.395 & 1.188 & 0.207 & 14.8 \\
    P(12,0) & 1.396 & 1.121 & 0.275 & 19.7 \\
    P(9,9) & 0.151 & 0.154 & 0.003 & 1.7 \\
    W(9,9) & 0.263 & 0.264 & 0.002 & 0.6 \\
    K(9,9) & 0.844 & 0.921 & 0.077 & 9.1 \\
    P(16,0) & 0.880 & 0.802 & 0.078 & 8.9 \\
    W(16,0) & 0.752 & 0.737 & 0.015 & 2.0 \\
    K(16,0) & 0.961 & 0.972 & 0.011 & 1.1 \\
    P(12,12) & 2.396 & 2.239 & 0.157 & 6.6 \\
    W(12,12) & 1.002 & 1.019 & 0.017 & 1.7 \\
    K(12,12) & 0.457 & 0.438 & 0.019 & 4.1 \\
    P(21,0) & 2.308 & 2.349 & 0.041 & 1.8 \\
    W(21,0) & 1.363 & 1.437 & 0.074 & 5.5 \\
    K(21,0) & 1.121 & 1.159 & 0.038 & 3.4 \\
    \midrule
    Mean & & & 0.072 & 5.8 \\
    Median & & & 0.040 & 3.7 \\
    RMSE & & & 0.109 & \\
    \bottomrule
  \end{tabular}
\end{table}

\section{Conclusions}

The central result of this work is that the response of confined water to an electric field is decided by the geometry of the channel rather than by the polarization of the water. The axial field aligns the dipoles to a similar degree in every tube studied, pristine or deformed, but only the circular cross sections of the pristine (9,9), (16,0) and, at stronger fields, (12,12) tubes accommodate the regular, fourfold hydrogen-bonded structure into which the aligned water condenses. Wrinkling or kneading the tube removes this possibility without weakening the polarization: deformation decouples the orientation of the dipoles from structural ordering and keeps the water mobile under fields that arrest it in the pristine channel. The results thus reveal a competition between field-induced crystallization of the confined water and deformation-induced melting, in the sense that the irregular walls of the deformed tubes prevent the fourfold hydrogen-bonded order that the field stabilizes in the circular channels. Field direction, field intensity, and deformation therefore act as coupled control parameters, which suggests that deformed or strained nanotube membranes may be used to switch off, preserve, or enhance water transport under external fields.

These predictions are within experimental reach. Vibrational spectroscopy can now probe the hydrogen-bond network of water inside individual CNTs and detect structural transitions of the confined water,\cite{xu2026hydrogen} so the field-induced ordering of pristine tubes and its suppression by deformation would be expected to appear as changes in the O--H stretching signature of the confined water. The machine-learning analysis adds a complementary perspective: the zero-field diffusion of each channel can be recovered from its response to the field, except in the subdiffusive water of the narrowest tubes, which indicates that the intrinsic transport properties of each channel persist under the field.

Each condition was simulated once, except for the arrested states, which were reproduced by independent replicas; longer simulations and additional replicas would be useful to establish the thresholds of the field-induced ordering more precisely, in particular for the (12,12) tube, and to quantify the lifetime of the hydrogen bonds in the ordered states. In addition, testing the machine-learning model on nanotubes left out of the training set, in particular those with a strong response to the field, would establish whether it can predict the diffusion in unseen geometries.

\section*{Electronic supplementary information}
The electronic supplementary information (ESI) contains oxygen-density maps of the pristine nanotubes for all field directions and intensities (Fig.~S1) and of the pristine, wrinkled, and kneaded (9,9), (16,0), (12,12), and (21,0) nanotubes (Fig.~S2); the anomalous diffusion exponent $n$ for all systems (Fig.~S3 and S4); the axial diffusion of the arrested water in two independent runs (Table~S1); the collective translation of the water column under axial fields (Table~S2); tests of the lateral box size (Table~S3); additional structural analyses (Fig.~S5--S9); and the zero-field diffusion predicted by two alternative neural networks, with a comparison of the three models and tests with the W(16,0) or the K(16,0) tube left out of training (Tables~S4--S8 and Fig.~S10).

\section*{Author contributions}
B.H.S.M.: conceptualization, methodology, software, investigation, formal analysis, data curation, visualization, writing -- original draft, writing -- review \& editing. G.W.P.: methodology and software (machine-learning model), formal analysis, writing -- original draft (machine-learning sections). H.C.: supervision (postdoctoral supervisor of B.H.S.M.), funding acquisition, writing -- review \& editing. E.E.M.: methodology (machine-learning model), supervision of G.W.P., writing -- review \& editing.

\section*{Conflicts of interest}
There are no conflicts to declare.

\section*{Data availability}
The LAMMPS input files, the analysis scripts, and the data underlying the figures and tables of this article and of its ESI, including the axial self-diffusion coefficients of all 182 simulated systems, are available from the corresponding author upon reasonable request.

\section*{Acknowledgements}
The authors gratefully acknowledge the financial support of the Fundação de Amparo à Pesquisa do Estado de Minas Gerais (FAPEMIG), the Conselho Nacional de Desenvolvimento Científico e Tecnológico (CNPq), and the National Institute of Science and Technology in Nanocarbon and 2D Materials (INCT Nanocarbono e Materiais 2D). This work benefited from the computational resources of the JLBorges Cluster, maintained by the Electronic Structure Group of the Physics Department of the Universidade Federal de Minas Gerais (UFMG). The authors also acknowledge the National Laboratory for Scientific Computing (LNCC/MCTI, Brazil) for providing HPC resources of the SDumont supercomputer (http://sdumont.lncc.br), which have contributed to the research results reported in this paper. E.E.M. acknowledges CNPq for a research fellowship. Finally, B.H.S.M. acknowledges FAPEMIG for a postdoctoral fellowship (Grant No. APD-01962-25).

\bibliographystyle{rsc}
\bibliography{references}

\end{document}